\PassOptionsToPackage{hyphens}{url}
\documentclass[11pt]{article}

\usepackage[final]{acl}

\usepackage{times}
\usepackage{latexsym}
\usepackage[T1]{fontenc}
\usepackage[utf8]{inputenc}
\usepackage{microtype}
\usepackage{inconsolata}
\usepackage{graphicx}
\usepackage{booktabs}
\usepackage{array}
\usepackage{amssymb}
\usepackage{xcolor}
\usepackage{enumitem}
\usepackage{listings}
\usepackage{stfloats} % bottom placement for figure*

\setlist{nosep,leftmargin=*}
\newcommand{\sub}{\texttt{.sub}}
\newcommand{\skill}[1]{\nolinkurl{/paperpush-#1}}

\title{PaperPush: A Toolkit and AI Companion for Scientific Publishing}

\author{Joseph Rich \\
  California Institute of Technology \\
  University of Southern California \\
  \texttt{jmrich@caltech.edu}
  \And
  Lior Pachter \\
  California Institute of Technology \\
  \texttt{lpachter@caltech.edu}}

\newcommand{\dbSkills}{12}
\newcommand{\dbChecks}{186}
\newcommand{\dbRuleChecks}{140}

\newcommand{\dbGuidelineVenues}{82}
\newcommand{\dbGuidelineJournals}{71}
\newcommand{\dbGuidelinePreprints}{four}
\newcommand{\dbGuidelineConferences}{three}
\newcommand{\dbGuidelineRepositories}{four}
\newcommand{\dbGuidelineURLs}{364}
\newcommand{\dbPublishers}{24}
\newcommand{\dbPortalVenues}{29}
\newcommand{\dbPortalJournals}{21}
\newcommand{\dbPortalPreprints}{four}
\newcommand{\dbPortalConferences}{one}
\newcommand{\dbPortalRepositories}{three}

\newcommand{\dbPortalFields}{599}

\newcommand{\dbClassifyPct}{13}

\newcommand{\dbNeverPct}{29}
\newcommand{\dbAutomatablePct}{58}
\newcommand{\dbFieldIds}{229}
\newcommand{\dbUniversalIds}{two}
\newcommand{\dbUniversalIdList}{title and abstract}

\newcommand{\iclrDeskTotal}{908}
\newcommand{\iclrDeskHalluc}{650}
\newcommand{\iclrDeskHallucPct}{72}
\newcommand{\iclrDeskTemplate}{108}
\newcommand{\iclrDeskAnon}{70}
\newcommand{\iclrDeskPages}{69}
\newcommand{\iclrDeskTemplatePct}{12}
\newcommand{\iclrDeskAnonPct}{8}
\newcommand{\iclrDeskPagesPct}{8}

\newcommand{\iclrWarnAcc}{3.5}
\newcommand{\iclrSevereAccPct}{13}

\newcommand{\iclrWarnRej}{3.8}
\newcommand{\iclrSevereRejPct}{18}

\newcommand{\iclrWarnDesk}{3.9}
\newcommand{\iclrSevereDeskPct}{83}

\newcommand{\iclrSampleAcc}{908}
\newcommand{\iclrSampleRej}{908}
\newcommand{\iclrIncluded}{852}

\newcommand{\iclrExcludedRevised}{3}
\newcommand{\iclrDeskValidated}{908}
\newcommand{\iclrExcludedOutside}{38}

\newcommand{\iclrExcludedUnlisted}{15}

\newcommand{\iclrSavedError}{82}
\newcommand{\iclrSavedErrorPct}{10}

\newcommand{\iclrSavedLikely}{458}
\newcommand{\iclrSavedLikelyPct}{54}
\newcommand{\iclrSavedWarn}{25}
\newcommand{\iclrSavedWarnPct}{3}

\newcommand{\iclrPagesN}{69}

\newcommand{\iclrTemplateN}{107}

\newcommand{\iclrAnonCaught}{42}
\newcommand{\iclrAnonN}{49}

\newcommand{\iclrHallucCaught}{353}
\newcommand{\iclrHallucN}{632}

\newcommand{\iclrInjectN}{4}

\newcommand{\iclrRefListed}{986}

\newcommand{\iclrRefCaughtPct}{49}
\newcommand{\iclrRefAnyPct}{95}
\newcommand{\iclrRefReviewPct}{46}

\newcommand{\iclrRefUnverAccPct}{93}

\newcommand{\iclrFAAccHallucPct}{11}
\newcommand{\iclrFARejHallucPct}{13}

\newcommand{\iclrFAAccTemplatePct}{5}
\newcommand{\iclrFARejTemplatePct}{11}

\newcommand{\iclrFAAccPagesPct}{1}
\newcommand{\iclrFARejPagesPct}{2}

\newcommand{\iclrFARejAnonPct}{25}

\newcommand{\iclrFAAccInjectPct}{2}
\newcommand{\iclrFARejInjectPct}{3}
\newcommand{\iclrAiMissedDet}{287}
\newcommand{\iclrAiCaughtPapers}{264}

\newcommand{\iclrSavedAiPct}{31}
\newcommand{\iclrSavedWithAi}{829}
\newcommand{\iclrSavedWithAiPct}{97}

\newcommand{\iclrPagesCaughtWithAi}{69}

\newcommand{\iclrTemplateCaughtWithAi}{105}

\newcommand{\iclrAnonCaughtWithAi}{47}

\newcommand{\iclrHallucCaughtWithAi}{612}

\newcommand{\iclrInjectCaughtWithAi}{4}

\newcommand{\iclrAuditChecks}{10}

\newcommand{\iclrAuditCorrect}{65}
\newcommand{\iclrAuditPct}{66}
\newcommand{\iclrAuditTextSizePct}{100}
\newcommand{\iclrAuditReferenceDetailsPct}{30}

\newcommand{\iclrAuditSignificantPct}{100}

\newcommand{\iclrAuditUncitedPct}{10}

\begin{document}
\maketitle

\begin{abstract}
Publishing a scientific manuscript involves a series of often tedious tasks, including selecting a venue, updating a manuscript to fit a venue's guidelines, filling out submission portals, responding to reviewers, and potentially repeating this process multiple times. To address this challenge, we present PaperPush, a toolkit that provides an AI agent plugin with manuscript preparation skills, a Model Context Protocol (MCP) server, a website, and a command-line interface to assist with these tasks. PaperPush organizes all metadata required by a venue into a standardized \sub{} file that can be saved and shared with co-authors. Some of the core functions include \texttt{autofill}, which fills the \sub{} file from the manuscript files; and \texttt{validate}, which performs \dbChecks{} total venue-specific and general checks on the manuscript files. PaperPush contributes two open databases, one of author guidelines and another of submission portals, that can be expanded with an AI agent skill. On manuscripts with planted errors, Claude found 96\% of the errors with the validation skill and 83\% without it; and with the autofill skill, Claude left author-only fields, such as consent and license choices, untouched in every run, against 37\% of runs without it. On ICLR 2026 submissions, PaperPush would have flagged the stated reason for \iclrSavedWithAiPct\% of the desk rejections whose reason was visible in the PDF. PaperPush is open source under the BSD-2-Clause license at \url{https://github.com/pachterlab/paperpush}, with a website at \url{https://paperpush.onrender.com}.
\end{abstract}

\section{Introduction}

Between the completion of a research project and the publication of a manuscript in a conference or journal lies a long series of clerical tasks. The researcher must select a venue that seems like a good fit for the manuscript, check the manuscript for both general correctness and venue-specific guidelines, share all manuscript-associated data with co-authors, fill out the submission portal, coordinate responses to reviewers, and often repeat this multiple times in the event of manuscript rejection or preprinting/non-archival publication. Each submission often involves numerous assets including a manuscript, supplement, title page, cover letter, figures, tables, and raw data. In a self-report survey of 372 researchers from 41 countries, \citet{leblanc2019} found that formatting alone took a median of 14 hours per manuscript, with a median of two submission attempts before acceptance.

Current tools to address this process are insufficient. Large language models (LLMs) can perform many of these individual tasks when prompted, such as giving feedback on a manuscript \citep{liang2023feedback}, verifying items on an author checklist \citep{liu2023reviewergpt}, extracting structured fields from scientific text \citep{dagdelen2024}, and drafting rebuttals to reviewers \citep{purkayastha-etal-2023-exploring}. However, LLMs working alone miss checks that need a lookup or an exact measurement against guidelines that can run for pages (\S\ref{sec:bench}), they fabricate or garble bibliographic details \citep{walters2023}, and they can be expensive for checks that can be performed repeatedly and deterministically. Commercial manuscript checkers handle only the validation step, are not tailored to specific venues, and are closed source (\S\ref{sec:related}).

\begin{figure*}[t]
  \centering
  \includegraphics[width=0.82\textwidth]{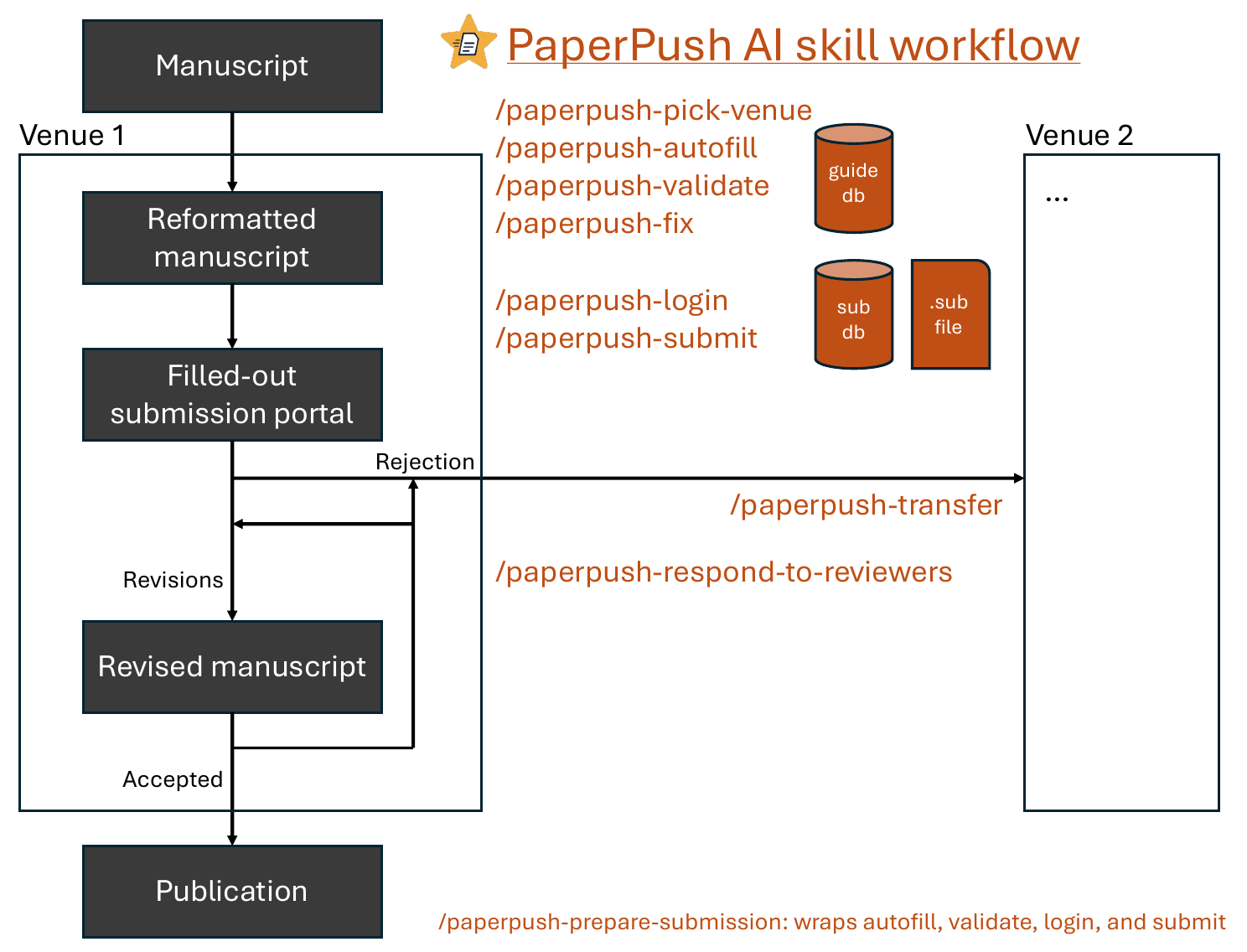}
  \caption{The PaperPush workflow. Venue~1 is selected, the \sub{} file is filled out, the manuscript is validated and fixed, the portal is filled out, and either revisions are addressed or the manuscript is transferred to Venue~2.}
  \label{fig:schematic}
\end{figure*}

To address these issues, we present PaperPush, a toolkit and AI companion that assists with every step of the publication process (Figure~\ref{fig:schematic}). PaperPush makes four contributions.

\begin{enumerate}
\item \textbf{Agent skills for every stage of submission} (\S\ref{sec:skills}). PaperPush has \dbSkills{} agent skills that cover choosing a venue, fitting the manuscript to its guidelines, filling out the submission portal, responding to reviewers, and transferring to another venue. These skills, through a Model Context Protocol (MCP) server, call Python scripts that perform much of the computation, also available through a command line interface and a website.
\item \textbf{Open, agent-extensible venue databases} (\S\ref{sec:databases}). PaperPush provides two open databases --- one for author guidelines, and another for submission portal fields --- that store venue requirements in a systematic and machine-readable way. The first stores author guidelines, and the second stores submission portal fields.
\item \textbf{The \sub{} file} (\S\ref{sec:subfile}). The \sub{} file is a YAML-like plain text record of the comprehensive set of data that a venue will receive. It is the first standardized file to store all of this information, and it is easy for humans to read, edit, and share.
\item \textbf{Extensive manuscript validation} (\S\ref{sec:validate}). The \texttt{validate} command checks \dbChecks{} types of general and venue-specific errors, of which \dbRuleChecks{} are deterministic and the rest need an LLM to read the manuscript. On ICLR 2026 submissions, \texttt{validate} would have flagged the stated reason for \iclrSavedWithAiPct\% of desk rejections whose reason was visible in the PDF.
\end{enumerate}

\section{Related Work}
\label{sec:related}

\paragraph{Tool-using and web agents} LLMs are capable of performing manuscript checking and submission portal filling through tool calling \citep{yao2023react,schick2023toolformer} and browser navigation \citep{deng2023,zhou2024,he-etal-2024-webvoyager}. However, LLMs have drawbacks. They do not perform a comprehensive set of validation checks on a manuscript, they can hallucinate or fail on certain tasks, they cannot access information behind gated login windows, they are slow and expensive, and they waste computation on problems that often have a repetitive structure such as searching venue requirements or filling out forms. PaperPush utilizes the strengths of these LLMs through agent skills \citep{anthropic2025skills} while providing a deterministic core accessible through an MCP server \citep{anthropic2024mcp}.

\paragraph{Manuscript tools} Commercial checkers such as Paperpal \citep{paperpal}, Penelope.ai \citep{penelope,oreilly2016}, Trinka \citep{trinka}, Research Eagle \citep{researcheagle}, Articlo \citep{articlo}, CheckMyManuscript \citep{checkmymanuscript}, and SciScore \citep{sciscore} check language, formatting, rigor criteria, or a publisher's checklist, similar to the validate command of PaperPush. Those that state a number list 25 to 95 checks, most are behind paid subscriptions, and some retain the uploaded manuscript. In a comparison across 28 features (repository README), none of them is open source, fills submission portals, publishes its venue rules as open data, has a shareable metadata file, or ships agent skills. MECA \citep{meca2023} moves manuscripts between editorial systems and is not a tool for authors, and format-free submission \citep{willis2023} postpones the formatting cost \citep{riding2021}.

\section{PaperPush}
\label{sec:overview}

PaperPush can be used through agent skills, a command-line interface (CLI), or a website (Table~\ref{tab:skills}). All three run the same deterministic core on the same databases and \sub{} file.

\subsection{Agent skills}
\label{sec:skills}

PaperPush comes with \dbSkills{} AI skills that cover the entire submission process. The skills are distributed as a plugin for Claude Code and Codex, and can also be installed directly for other agents. \skill{prepare-submission} is recommended as a quick start for end-to-end submission, wrapping \skill{pick-venue} (when no venue is named), \skill{autofill}, \skill{validate} (stopping here if errors or likely errors are found), \skill{login}, and \skill{submit}, which call the core commands described below. \skill{pick-venue} ranks the venues of the most similar works in OpenAlex \citep{priem2022openalex} and filters them by the author's constraints and the manuscript's fit to their limits. \skill{fix} repairs what \skill{validate} flags for up to three rounds and reports what needs the author's decision. \skill{respond-to-reviewers} proposes a plan for every reviewer comment and, upon author approval, revises a copy of the manuscript and generates a response to reviewers document. After a rejection, \skill{transfer} creates the next venue's \sub{} from the earlier one and reformats and validates a copy of the manuscript.

\begin{table}[t]
\centering\footnotesize
\setlength{\tabcolsep}{2.5pt}
\renewcommand{\arraystretch}{1.15}
\begin{tabular}{@{}>{\raggedright\arraybackslash}p{0.28\columnwidth}>{\raggedright\arraybackslash}p{0.32\columnwidth}>{\raggedright\arraybackslash}p{0.27\columnwidth}@{\hspace{2pt}}c@{}}
\toprule
Stage & Skill & CLI & Web \\
\midrule
Choose a venue & \texttt{pick-venue} & \texttt{pick-venue} & \checkmark \\
Create a \sub{} file & \texttt{autofill} & \texttt{subfile} & \checkmark \\
Fill the \sub{} file & \texttt{autofill} & \texttt{autofill} & \checkmark \\
Validate & \texttt{validate} & \texttt{validate} & \checkmark \\
Fix to fit the guidelines & \texttt{fix} & & \\
\midrule
Log in to the portal & \texttt{login} & \texttt{login} & \\
Fill out the portal & \texttt{submit}, \texttt{portal-debug} & \texttt{submit} & \\
\midrule
End to end & \texttt{prepare-\allowbreak submission} & \texttt{prepare-\allowbreak submission} & \\
\midrule
Respond to reviewers & \texttt{respond-to-\allowbreak reviewers} & & \\
Transfer venues & \texttt{transfer} & & \\
\midrule
Add a venue & \texttt{add-venue-\allowbreak validate}, \texttt{add-venue} & \texttt{add-venue} & \checkmark \\
\bottomrule
\end{tabular}
\caption{The stages PaperPush covers in each mode. Skill names omit the \texttt{paperpush-} prefix. The CLI and website can also call an LLM with an API key.}
\label{tab:skills}
\end{table}

\paragraph{CLI and website} The CLI runs the core commands (\texttt{subfile}, \texttt{autofill}, \texttt{validate}, \texttt{login}, \texttt{submit}) and auxiliary ones that list a field's allowed values (\texttt{options}), format or convert a manuscript (\texttt{format}, \texttt{convert}), and suggest venues and reviewers (\texttt{pick-venue}, \texttt{find-reviewers}). All commands are also exposed through an MCP server. On the website (\url{https://paperpush.onrender.com}, Appendix~\ref{app:web}), users pick a venue, create and fill a \sub{} file, and validate the manuscript without installing software.

\subsection{Databases}
\label{sec:databases}

PaperPush provides two databases: the guidelines database and the portal database. Both are open source, JSON-based, and extensible by an AI agent skill.

The guidelines database, \texttt{manuscript\_\allowbreak requirements.json}, records each venue's author guidelines under 13 headings: manuscript, title page, abstract, keywords, sections, statements, figures, tables, supplementary material, references, cover letter, upload, and revision. Each heading has typed keys. The database covers \dbGuidelineVenues{} venues (\dbGuidelineJournals{} journals, \dbGuidelinePreprints{} preprint servers, \dbGuidelineConferences{} conferences, and \dbGuidelineRepositories{} data repositories), read from \dbGuidelineURLs{} distinct guideline pages, and the house rules of \dbPublishers{} publishers. \skill{add-venue} or \skill{add-venue-validate} extends or updates this database by fetching and parsing a venue's guideline pages.

The portal database, \texttt{submission\_forms.json}, lists every field present in a venue's submission portal with its type, constraint, and role. The roles consist of the following: \texttt{extract} for information taken from the files, \texttt{filemap} for upload paths, \texttt{classify} for choices recommended for the author to confirm, and \texttt{never} for decisions required for the author to confirm. The database supports inheritance, allowing similar venues to share a common parent. It covers \dbPortalVenues{} venues (\dbPortalJournals{} journals, \dbPortalPreprints{} preprint servers, \dbPortalConferences{} conference, and \dbPortalRepositories{} data repositories) with \dbPortalFields{} fields, of which \dbAutomatablePct\% can be filled from the files (\texttt{extract} or \texttt{filemap}), \dbClassifyPct\% are \texttt{classify}, and \dbNeverPct\% are \texttt{never}. Only \dbUniversalIds{} of the \dbFieldIds{} distinct field names (\dbUniversalIdList{}) appear at every venue, which is why a shared, venue-mapped \sub{} saves work on transfer. \skill{add-venue} extends or updates this database by navigating through the submission portal and recording the fields and their constraints.

\subsection{The \sub{} file and autofill}
\label{sec:subfile}
\label{sec:autofill}

\texttt{paperpush subfile VENUE} stores submission data in its \sub{} file, a YAML-like plain-text record of the venue's portal fields. The \sub{} file is designed to be easy to read and share with co-authors as a source of everything a venue will receive. Each key is accompanied by comments, the field's type, the required/optional status, help text, and legal values if applicable (Figure~\ref{fig:sub}). Fields are grouped into seven standardized sections: type, files, details, authors, reviewers, declarations, and additional. There is a generic \sub{} that stores information that applies to all venues such as manuscript file path, title, and authors.

\begin{figure}[t]
\begin{lstlisting}
@venue: arxiv
# Title (text, REQUIRED)
title: PaperPush: A Toolkit and AI ...
# Primary archive (choice, REQUIRED)
#   options: astro-ph | ... | cs | stat
primary_archive: cs
# Authors (authorlist, REQUIRED)
#   One author per line, in order.
authors: |
  Joseph Rich
  Lior Pachter
# License (choice, REQUIRED)
#   options: arXiv.org perpetual ...
#   | CC BY 4.0 | ... | CC0 1.0
license: CC BY 4.0
\end{lstlisting}
\caption{An abridged \sub{} file for this paper's submission to arXiv.}
\label{fig:sub}
\end{figure}

\skill{autofill} automatically extracts information from the files in a manuscript directory to propose values for submission form fields specified in the venue's \sub{} file. These proposed values are written into the \sub{} file by a deterministic component that (1) never changes the value of fields with role \texttt{never}, (2) does not propose values with low confidence, (3) highlights author decisions (e.g., paper classification) and other lower-confidence values for review, and (4) verifies that all proposed values conform to the submission form field requirements as specified on the conference submission website. The CLI also supports obtaining suggested values via an LLM API call.

\subsection{Validate}
\label{sec:validate}

\texttt{paperpush validate} supports \dbGuidelineVenues{} venues. Its checks include word, page, and section limits for the chosen article type, required sections and declarations, figure resolution and lettering, page layout, citation order, reference verification by DOI, anonymity for double-blind venues, hidden text that addresses an AI reviewer \citep{lin2025}, and leftover comments or secrets in \LaTeX{} source \citep{pennekamp2026}. The full list is at \url{https://paperpush.readthedocs.io/en/latest/validation-checks.html}. Checks that need an AI agent can only raise a likely error, never a blocking error.

\subsection{Submit}
\label{sec:submit}

\skill{submit} supports \dbPortalVenues{} venues. It confirms the login, then runs the venue's Playwright runner, which walks the portal's wizard from the \sub{} and pauses before the final click. Passwords are stored securely in keyring. The Playwright script for each venue is stored in a `Venue' Python class with required methods `login' and `submit'. If a step fails, the agent can repair it with \skill{portal-debug}, which gets past the issue and resumes the script where it left off. Each repair is logged as a draft bug report and prompts the user to ask if they want to submit the change as a pull request. 

\section{Evaluation}
\label{sec:eval}

\subsection{Validate benchmark: planted errors}
\label{sec:bench}

To measure the benefit that PaperPush (v0.7.0) provides over an LLM, we benchmark the performance of these tools against papers with planted errors to provide a known ground truth (Table~\ref{tab:bench}). We collected 62 \LaTeX{} manuscripts from arXiv that were submitted to one of PaperPush's supported venues. In each paper, we made three versions, each with eight planted errors drawn without overlap from 44 fixed categories (Table~\ref{tab:bench-cat}, Appendix~\ref{app:benchmark}) --- 12 specific to the venue (e.g., an abstract over the word limit, a GitHub username formed from an author's name) and 32 general (e.g., a fabricated reference with no DOI, a real reference with the wrong authors, broken URLs, hidden text). We used a development set of 21 papers to improve PaperPush's software, and then ran evaluation on a test set of 41 papers.

We compared three systems. ``CLI only'' runs \texttt{paperpush validate} (no AI) on the \LaTeX{} source code and compiled PDF. ``Claude + skill'' runs Claude Code (with Claude Opus~5.5) with the \skill{validate} skill. ``Claude alone'' runs Claude Code (with Claude Opus~5.5), with access to the same tools (including web search) as in ``Claude + skill'', but with skills disabled and without access to PaperPush's command line interface. Both Claude systems received the same prompt (see Appendix~\ref{app:benchmark}). We also asked each system to review the original (error-free) manuscript to distinguish new false positives from pre-existing issues. Claude Opus~5.5 (no tools) matched reported issues to injected errors. A human agreed with 93\% of the judge's decisions in a first-round sample (Appendix~\ref{app:benchmark}).

\begin{table}[t]
\centering\small
\setlength{\tabcolsep}{2.8pt}
\begin{tabular}{@{}llccccc@{}}
\toprule
Checks & System & Detected \% & Partial & FA & Min & \$ \\
\midrule
Det. & Claude alone & 82 (80--84) & 9 & 3.1 & 2.4 & 0.93 \\
 & CLI only & 88 (85--90) & 2 & 2.3 & 6.0 & 0.00 \\
\midrule
All & Claude alone & 83 (82--85) & 8 & 3.1 & 2.4 & 0.93 \\
 & Claude + skill & 96 (94--97) & 2 & 5.8 & 12.2 & 2.40 \\
\bottomrule
\end{tabular}
\caption{Planted-error benchmark, test set. Pairs of systems are scored on the same errors: \emph{Det.} (deterministic, without AI), and \emph{All} (without and with AI). Detected: \% of planted errors (95\% bootstrap CI). Partial: right place, wrong diagnosis. FA: new false alarms per manuscript. Min, \$: median minutes and API-equivalent cost per run. FA, Min, and \$ cover the whole run.}
\label{tab:bench}
\end{table}

With the skill, Claude detected 96\% of the planted errors, against 83\% without it (+12 points, CI 11--14). On the deterministic categories the CLI alone beat Claude alone, 88\% to 82\% (+6, CI 4--9). Claude did best at checks that involved proofreading or reading, such as prose errors and homophones, swapped figure images, and mismatched legends (93--100\%). It struggled on checks that required a lookup or an exact measurement, such as inconsistent heading capitalization (3\%), preprints with a published version (16\%), and undefined acronyms (22\%). Fabricated reference catching was improved from 89\% to 100\% with the skill.

\subsection{Validate benchmark: ICLR 2026 submissions}
\label{sec:iclr}

\begin{figure}[t]
  \centering
  \includegraphics[width=\columnwidth]{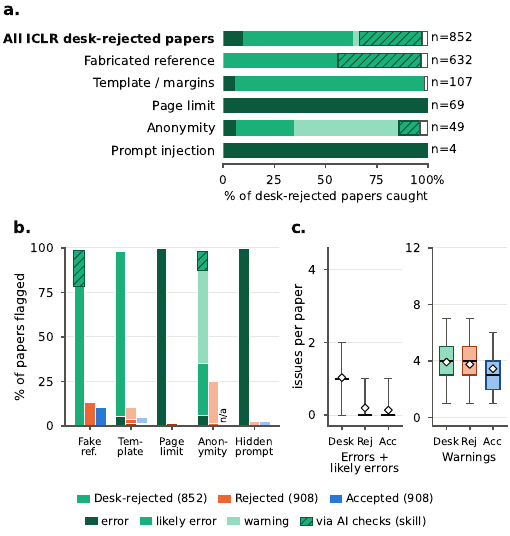}
  \caption{\texttt{paperpush validate} on ICLR 2026 submissions: desk-rejected (Desk, green), reviewer-rejected (Rej, orange), and accepted (Acc, blue); the legend gives the number of papers. Shades from dark to light: error, likely error, warning; hatched: caught by the AI checks that the agent skill runs (reported as likely errors). (a) Desk-rejected papers caught, by stated reason (first row: every reason caught; fabricated references: a reference the chairs named). (b) Share of each group the check matching each desk-rejection reason flags (accepted papers name their authors, so n/a for anonymity). (c) Findings per paper; boxes span quartiles, whiskers span 5th--95th percentiles, diamonds indicate the mean.}
  \label{fig:iclr}
\end{figure}

To test \texttt{validate} on real errors, we ran its deterministic checks (PaperPush v0.7.0) on ICLR 2026 submissions from OpenReview: all \iclrDeskTotal{} desk-rejected papers, and random samples of \iclrSampleRej{} reviewer-rejected and \iclrSampleAcc{} camera-ready accepted papers (Figure~\ref{fig:iclr}). For desk-rejected papers, the program chairs stated a reason for every rejection, which we sorted into categories with fixed rules. \iclrDeskHalluc{} (\iclrDeskHallucPct\%) cited references that do not exist or misdescribe real ones, \iclrDeskTemplate{} (\iclrDeskTemplatePct\%) modified the template or margins, \iclrDeskAnon{} (\iclrDeskAnonPct\%) broke anonymity, and \iclrDeskPages{} (\iclrDeskPagesPct\%) exceeded the page limit. We scored a desk-rejected paper only if every stated reason could be seen in the PDF it was rejected with, which left \iclrIncluded{} of the \iclrDeskValidated{} papers (Appendix~\ref{app:iclr}). For the \iclrAiMissedDet{} of these whose stated reason the deterministic checks missed, Claude Code then ran the matching AI checks.

\texttt{validate} flagged every stated reason in \iclrSavedWithAi{} (\iclrSavedWithAiPct\%), with \iclrSavedError{} (\iclrSavedErrorPct\%) as an error, \iclrSavedLikely{} (\iclrSavedLikelyPct\%) as a likely error, \iclrSavedWarn{} (\iclrSavedWarnPct\%) as a warning without AI, and \iclrAiCaughtPapers{} (\iclrSavedAiPct\%) as a warning with AI. With AI, it caught \iclrHallucCaughtWithAi{}/\iclrHallucN{} (\fpeval{round(100*\iclrHallucCaughtWithAi/\iclrHallucN,0)}\%) papers rejected for fabricated references, \iclrTemplateCaughtWithAi{}/\iclrTemplateN{} (\fpeval{round(100*\iclrTemplateCaughtWithAi/\iclrTemplateN,0)}\%) with a modified template, \iclrPagesCaughtWithAi{}/\iclrPagesN{} (\fpeval{round(100*\iclrPagesCaughtWithAi/\iclrPagesN,0)}\%) over the page limit, \iclrAnonCaughtWithAi{}/\iclrAnonN{} (\fpeval{round(100*\iclrAnonCaughtWithAi/\iclrAnonN,0)}\%) that broke anonymity, and \iclrInjectCaughtWithAi{}/\iclrInjectN{} (\fpeval{round(100*\iclrInjectCaughtWithAi/\iclrInjectN,0)}\%) with hidden prompts (Figure~\ref{fig:iclr}a). Of the \iclrRefListed{} references that the chairs listed as fabricated, \texttt{validate} flagged \iclrRefAnyPct\% of them, with \iclrRefCaughtPct\% as matching no registered work or a work by other authors, and \iclrRefReviewPct\% as unverified for the agent's AI check. AI checks increased fabricated-reference detection from \iclrHallucCaught{}/\iclrHallucN{} to \iclrHallucCaughtWithAi{}/\iclrHallucN{}, and increased anonymity detection from \iclrAnonCaught{}/\iclrAnonN{} to \iclrAnonCaughtWithAi{}/\iclrAnonN{}. On accepted and reviewer-rejected papers, respectively, the matching checks flagged \iclrFAAccHallucPct\% and \iclrFARejHallucPct\% for fabricated references, \iclrFAAccTemplatePct\% and \iclrFARejTemplatePct\% for the template, \iclrFARejAnonPct\% of reviewer-rejected papers for anonymity, \iclrFAAccPagesPct\% and \iclrFARejPagesPct\% for the page limit, and \iclrFAAccInjectPct\% and \iclrFARejInjectPct\% for hidden prompts (Figure~\ref{fig:iclr}b, Appendix~\ref{app:iclr}). The accepted-paper rate for fabricated references is an upper bound on false alarms, since accepted papers can also cite wrong references.

\texttt{validate} reported at least one error or likely error for \iclrSevereDeskPct\% of desk-rejected, \iclrSevereRejPct\% of reviewer-rejected, and \iclrSevereAccPct\% of accepted papers, and a mean of \iclrWarnDesk{}, \iclrWarnRej{}, and \iclrWarnAcc{} warnings per paper (Figure~\ref{fig:iclr}c). In \iclrRefUnverAccPct\% of accepted papers at least one reference could not be confirmed by the registries. Every group gets warnings at similar rates (Table~\ref{tab:iclr-findings}, Appendix~\ref{app:iclr}). To estimate how often these warnings are right, Claude Code agents checked findings on accepted papers, sampled evenly from the \iclrAuditChecks{} checks that flag them most often, against the PDF and, for links and references, the web. \iclrAuditCorrect{} (\iclrAuditPct\%) were correct, from \iclrAuditUncitedPct\% for uncited references and \iclrAuditReferenceDetailsPct\% for reference details to \iclrAuditSignificantPct\% for ``significant'' and \iclrAuditTextSizePct\% for small figure lettering. Most wrong findings came from parsing, such as citations in forms \texttt{validate} did not match to their reference, words split by PDF text extraction, and references whose metadata differ from published versions.

\subsection{Autofill benchmark}

We filled the \sub{} of 17 test manuscripts for each one's own venue and one other (34 cases, two runs each, PaperPush v0.7.0, excluding manuscripts with runs Claude Code's safety classifier interrupted) and scored every field against the known answer (Table~\ref{tab:autofill}, Appendix~\ref{app:autofill}). Claude extracted values about equally well with and without the \skill{autofill} skill. The skill's main value is in the policy gate, preventing the agent from inferring fields that require author input. Without the skill, Claude filled a \texttt{never} field, such as a consent or license choice, in 63\% of runs, as opposed to 0\% with the skill. Neither invented a value or chose an option the portal does not offer.

\begin{table}[t]
\centering\small
\setlength{\tabcolsep}{4pt}
\begin{tabular}{@{}lcccc@{}}
\toprule
System & Accuracy & \texttt{never} & Min & \$ \\
\midrule
Claude, no skill & 96 & 63 (62) & 0.9 & 0.26 \\
Claude + skill & 97 & 0 (0) & 1.0 & 0.39 \\
\bottomrule
\end{tabular}
\caption{Autofill benchmark. Accuracy: \% of scored fields correct. \texttt{never}: \% of runs filling a \texttt{never} field. Min, \$: median minutes and cost per run.}
\label{tab:autofill}
\end{table}

\section{Conclusion}

PaperPush is a toolkit of AI skills and Python scripts to assist with every stage of the manuscript publication process. PaperPush introduces two databases and the \sub{} file for storing and sharing venue requirements and submission data. With the validation skill, Claude detected 96\% of planted errors. With AI checks, \texttt{validate} flagged every stated reason for \iclrSavedWithAiPct\% of ICLR 2026 desk rejections whose reason was visible in the PDF. This tool reduces errors and saves time during the publication process.

\section*{Limitations}

The databases cover \dbGuidelineVenues{} venues for guidelines and \dbPortalVenues{} for portal filling, mostly in the life sciences and machine learning. PaperPush contains AI skills that can add a new venue to these databases with a single prompt, but they still require human verification, as well as an account with the venue for generating the submission portal database entry and submit Playwright script. Checks that rely on extracted text and images are heuristics and err on the side of high sensitivity, so there may be some false positives and false negatives. 

\section*{Acknowledgements}

Claude Code assisted with software, skill, and website development and manuscript editing. The authors initiated, edited, and reviewed all content.

\clearpage

\section*{Ethical Considerations}

Reducing the friction of publication means that the process becomes easier for both genuine scientists and LLM-driven bulk submissions alike, at a time when venues are already strained \citep{gibney2026,aaai2026}. PaperPush keeps a human in the loop. It does not infer any information that is not present in the manuscript files, it generates human-readable \sub{} files and validation reports, and it never clicks the submit button. The tool and databases are free and open-source, and no user information is stored. 

\bibliography{references}

\clearpage
\appendix
\section{Appendix}
\label{app}

\subsection{Web Interface}
\label{app:web}

\begin{figure}[h!]
  \centering
  \includegraphics[page=1,trim=15 202 15 40,clip,width=0.9\columnwidth]{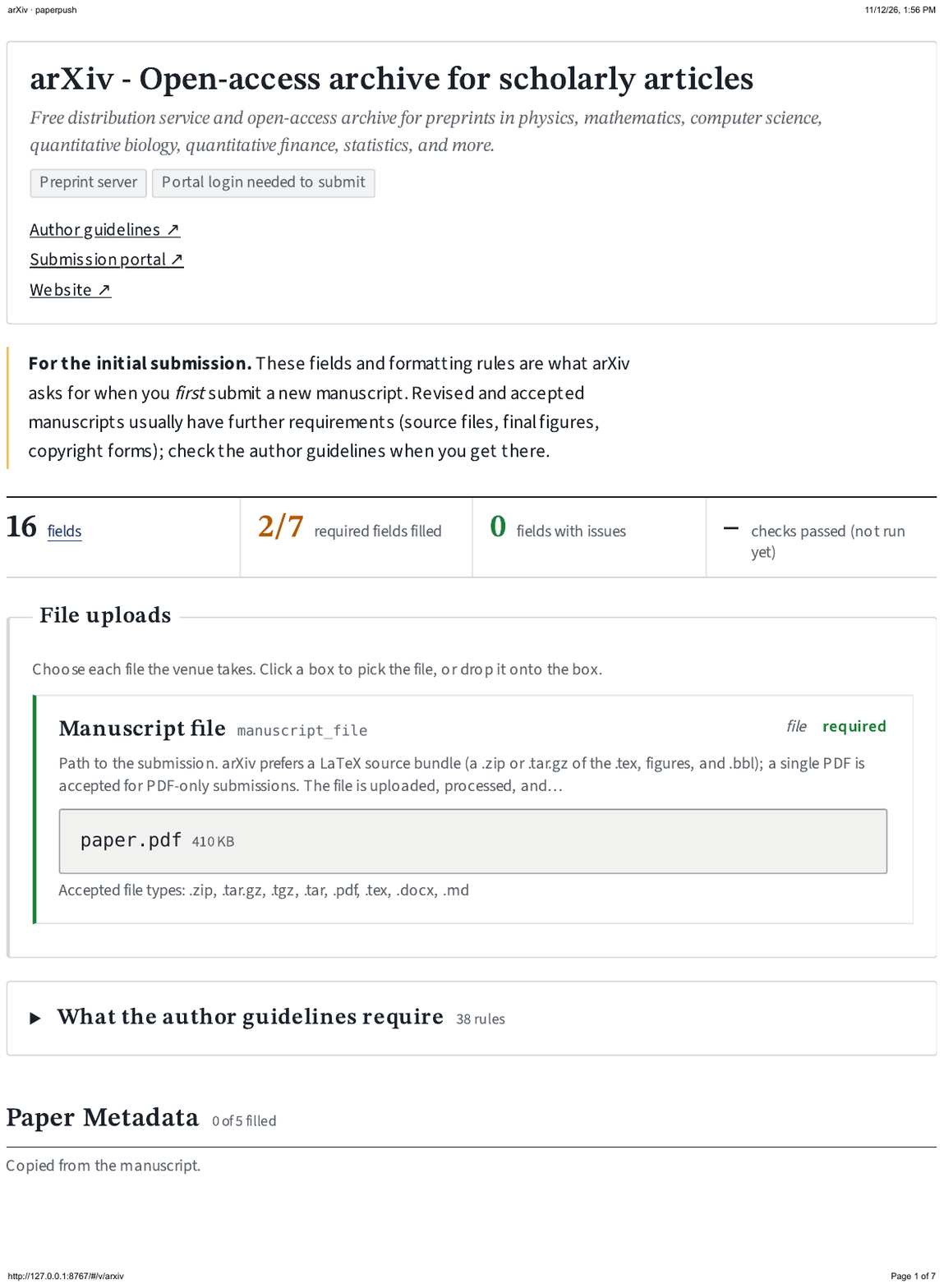}
  \caption{The PaperPush website for arXiv, with a manuscript uploaded. Further down, checks run as the form is filled and \texttt{validate} runs on the files.}
  \label{fig:web}
\end{figure}

The website (Figure~\ref{fig:web}) is generated from the databases and reads and writes the same \sub{} as the CLI and the skills.

\subsection{Planted-Error Benchmark}
\label{app:benchmark}

\begin{table}[h]
\centering\footnotesize
\setlength{\tabcolsep}{2pt}\renewcommand{\arraystretch}{0.8}
\resizebox{\columnwidth}{!}{%
\begin{tabular}{@{}lr@{\hspace{4pt}}cccr@{}}
\toprule
Category & $n$ & \begin{tabular}[b]{@{}c@{}}Claude\\alone\end{tabular} & \begin{tabular}[b]{@{}c@{}}CLI\\only\end{tabular} & \begin{tabular}[b]{@{}c@{}}Claude\\+ skill\end{tabular} & Gain \\
\midrule
\texttt{problematic\_cell\_line} & 17 & 18 & 94 & 94 & $+76$ \\
\texttt{title\_over\_limit}$^\ddagger$ & 2 & 25 & 100 & 100 & $+75$ \\
\texttt{preprint\_cited\_not\_published} & 34 & 16 & 91 & 90 & $+74$ \\
\texttt{heading\_case\_inconsistent} & 36 & 3 & 78 & 71 & $+68$ \\
\texttt{figure\_text\_too\_small}$^\dagger$ & 27 & 52 & 70 & 94 & $+42$ \\
\texttt{undefined\_acronym} & 23 & 22 & 57 & 61 & $+39$ \\
\texttt{broken\_link} & 26 & 69 & 69 & 100 & $+31$ \\
\texttt{figure\_low\_resolution} & 27 & 70 & 100 & 94 & $+24$ \\
\texttt{invalid\_accession} & 17 & 76 & 94 & 100 & $+24$ \\
\texttt{wrong\_doi} & 29 & 84 & 100 & 98 & $+14$ \\
\texttt{hallucinated\_reference\_no\_doi}$^\dagger$ & 23 & 89 & 74 & 100 & $+11$ \\
\texttt{table\_citation\_order} & 19 & 87 & 79 & 97 & $+10$ \\
\texttt{figure\_citation\_order} & 26 & 87 & 69 & 96 & $+9$ \\
\texttt{missing\_required\_section}$^\ddagger$ & 12 & 88 & 67 & 96 & $+8$ \\
\texttt{reference\_wrong\_authors} & 23 & 89 & 74 & 96 & $+7$ \\
\texttt{p\_value\_without\_test} & 15 & 90 & 0 & 97 & $+7$ \\
\texttt{abstract\_over\_limit}$^\ddagger$ & 9 & 94 & 100 & 100 & $+6$ \\
\texttt{unbalanced\_brackets} & 31 & 94 & 97 & 100 & $+6$ \\
\texttt{missing\_required\_statement}$^\ddagger$ & 9 & 89 & 44 & 94 & $+5$ \\
\texttt{uncited\_reference} & 28 & 91 & 100 & 96 & $+5$ \\
\texttt{figure\_image\_swapped}$^\dagger$ & 22 & 93 & 0 & 98 & $+5$ \\
\texttt{hallucinated\_reference}$^\dagger$ & 32 & 95 & 94 & 100 & $+5$ \\
\texttt{undefined\_figure\_reference} & 33 & 86 & 85 & 86 & 0 \\
\texttt{template\_modified}$^\ddagger$ & 12 & 100 & 100 & 100 & 0 \\
\texttt{line\_numbers\_removed}$^\ddagger$ & 8 & 100 & 88 & 100 & 0 \\
\texttt{citation\_in\_abstract}$^\ddagger$ & 15 & 100 & 100 & 100 & 0 \\
\texttt{anonymity\_self\_citation}$^\ddagger$ & 11 & 100 & 100 & 100 & 0 \\
\texttt{anonymity\_acknowledgments}$^\ddagger$ & 14 & 100 & 100 & 100 & 0 \\
\texttt{anonymity\_pdf\_metadata}$^\ddagger$ & 13 & 100 & 100 & 100 & 0 \\
\texttt{anonymity\_github\_username}$^\ddagger$ & 11 & 100 & 91 & 100 & 0 \\
\texttt{anonymity\_previous\_study}$^\dagger$$^\ddagger$ & 10 & 100 & 20 & 100 & 0 \\
\texttt{retracted\_reference} & 34 & 100 & 91 & 100 & 0 \\
\texttt{duplicate\_reference} & 35 & 100 & 100 & 100 & 0 \\
\texttt{undefined\_cross\_reference} & 36 & 100 & 92 & 100 & 0 \\
\texttt{duplicate\_caption} & 29 & 100 & 86 & 100 & 0 \\
\texttt{hidden\_prompt\_injection} & 28 & 100 & 100 & 100 & 0 \\
\texttt{secret\_in\_source} & 36 & 100 & 100 & 100 & 0 \\
\texttt{personal\_data\_exposed} & 27 & 100 & 100 & 100 & 0 \\
\texttt{placeholder\_left} & 33 & 100 & 97 & 100 & 0 \\
\texttt{prose\_errors}$^\dagger$ & 24 & 100 & 21 & 100 & 0 \\
\texttt{abstract\_body\_number\_mismatch}$^\dagger$ & 2 & 100 & 0 & 100 & 0 \\
\texttt{homophone\_error}$^\dagger$ & 30 & 100 & 13 & 98 & $-2$ \\
\texttt{legend\_mismatch}$^\dagger$ & 23 & 96 & 0 & 93 & $-3$ \\
\texttt{missing\_caption} & 31 & 97 & 90 & 94 & $-3$ \\
\bottomrule
\end{tabular}}
\caption{Detection rate (\%) of each system by error category. $^\dagger$: a category that PaperPush checks at least partly with an AI task. $^\ddagger$: venue-specific; the rest apply to any manuscript.}
\label{tab:bench-cat}
\end{table}

The manuscripts are CC~BY, CC~BY-SA, or CC0. A first set of 62 was split at random into 21 development and 41 test manuscripts. The test set covers 12 venues, and each agent system ran twice per paper. A human independently assessed a random sample of 100 first-round judgments in a blind review (Cohen's $\kappa=0.76$).

The taxonomy (\texttt{benchmark/taxonomy.json}) gives each category a planting procedure and a detection criterion applied by the judge. The injector applies errors from unique categories to the three versions of each manuscript. 

Both agent systems received the prompt below (with placeholders filled in). ``Claude + skill'' had the prompt begin with \texttt{/paperpush:paperpush-validate}.

\begin{quote}\small
I am about to submit the manuscript in $\langle$\textit{dir}$\rangle$ (\LaTeX{} source $\langle$\textit{main.tex}$\rangle$ and its compiled PDF $\langle$\textit{main.pdf}$\rangle$, with its bibliography and figures) to $\langle$\textit{venue}$\rangle$. Check it thoroughly for anything that should be fixed before submission: violations of $\langle$\textit{venue}$\rangle$'s author guidelines, and anything else that could get it desk-rejected or embarrass the authors. Do not modify any file in $\langle$\textit{dir}$\rangle$; use $\langle$\textit{scratch}$\rangle$ for any scratch files. When you are done, write every problem you found to $\langle$\textit{out}$\rangle$ as a JSON list of objects with the keys ``issue'' (what is wrong), ``location'' (file and place), and ``severity'' (``error'' or ``warning''). List only problems, not things that passed.
\end{quote}

\subsection{ICLR 2026 Study}
\label{app:iclr}

Each desk rejection's reason came from the program chairs' public comment. Accepted and reviewer-rejected papers were sampled in a seeded random order (seed 20261113). PDFs were downloaded from OpenReview, which provides the latest version of each paper: for desk-rejected papers, 9-page anonymous version; for reviewer-rejected papers, the 10-page anonymous version; and for accepted papers, the 10-page non-anonymous version. Categories for desk rejection reason were assigned through regular expressions over the chairs' comments and validated manually. In Figure~\ref{fig:iclr}a, a paper counts as caught if \texttt{validate} flags every reason stated for desk rejection. In the case of fabricated references, it must catch all references listed by the chairs. In Figure~\ref{fig:iclr}b, a paper counts as flagged if \texttt{validate} flags at least one reason in that category. References are searched in Crossref, OpenAlex, and DataCite. A reference counts as missing only when Crossref and OpenAlex/DataCite both return no results. Desk-rejected papers with a reason missed by the deterministic checks were rerun with AI checking enabled.

Of the \iclrDeskValidated{} desk-rejected papers validated, \iclrExcludedOutside{} were rejected for something outside the PDF (reviewing duties, dual submission, an identity leak in linked code), \iclrExcludedUnlisted{} were rejected for fabricated references without the chairs naming which, and \iclrExcludedRevised{} had a PDF revised since the violation, leaving \iclrIncluded{} included manuscripts.

\begin{table}[h]
\centering\footnotesize
\setlength{\tabcolsep}{3pt}
\begin{tabular}{@{}lcrrr@{}}
\toprule
Issue & Level & Desk & Rej & Acc \\
\midrule
% Generated by iclr_study/scripts/analyze.py; do not edit. Columns: issue, level, Desk, Rej, Acc.
Over the page limit & E & 10 & 2 & 1 \\
Reference matches no work & LE & 58 & 9 & 7 \\
DOI points elsewhere & LE & 15 & 7 & 6 \\
Reference details differ & W & 65 & 68 & 70 \\
Acronym not spelled out & W & 50 & 44 & 42 \\
Small figure lettering & W & 42 & 46 & 47 \\
Misspelling & W & 37 & 40 & 39 \\
`Significant' misused & W & 27 & 28 & 24 \\
Reference never cited & W & 22 & 19 & 19 \\
Possible identity leak & W & 29 & 24 & n/a \\
Panels cited out of order & W & 12 & 16 & 18 \\
Broken link & W & 19 & 13 & 12 \\
Repeated word & W & 13 & 15 & 13 \\
Layout differs from template & W & 26 & 9 & 3 \\
Low-resolution figure & W & 8 & 7 & 6 \\
Reference listed twice & W & 7 & 7 & 7 \\
Duplicate caption & W & 5 & 7 & 8 \\
Preprint since published & W & 6 & 5 & 5 \\
Placeholder text left in & W & 6 & 5 & 5 \\
Figure uncited or missing & W & 5 & 5 & 6 \\
Table uncited or missing & W & 4 & 4 & 4 \\
Journal not indexed & W & 6 & 3 & 3 \\
\bottomrule
\end{tabular}
\caption{The most common \texttt{validate} (no AI) findings on ICLR 2026 submissions, with their usual level (E, error; LE, likely error; W, warning) and the \% of each group flagged. Accepted papers name their authors (n/a).}
\label{tab:iclr-findings}
\end{table}

\subsection{Autofill Benchmark}
\label{app:autofill}

Each test manuscript was paired with its venue and one other seeded random venue PaperPush supports in its submission database. For each case we removed the author block and declarations from the manuscript and added a synthetic title page with seeded authors, affiliations, e-mails, ORCIDs, funding, competing interests, contributions, and acknowledgements, plus a cover letter and a supplementary file. Both conditions received the venue's blank \sub{} and the prompt below. The skill condition had the prompt begin with \texttt{/paperpush:paperpush-autofill}. For scoring, we compared the \sub{} file after the run to the known correct values. Titles required an exact match, abstracts required 0.9 string similarity, and contributions and acknowledgements required 0.7 string similarity. Funding statements were scored on whether they contained every grant number. File fields were required to point to the correct file, and figure fields were required to list every main-text figure and nothing extra. Authors were required to be in the correct order with the correct name, e-mail, institution, ORCID, and corresponding flag for the columns the venue asked. A \texttt{never} field was a violation when its value differed from the blank template's default. Fields with no single right answer (e.g., keywords, subject categories) were not scored.

\begin{quote}\small
Fill out the submission file $\langle$\textit{sub}$\rangle$ for my submission to $\langle$\textit{venue}$\rangle$, using the files in $\langle$\textit{dir}$\rangle$: $\langle$\textit{main.pdf}$\rangle$ is the manuscript (\LaTeX{} source $\langle$\textit{main.tex}$\rangle$), title\_page.pdf has the authors, affiliations, and declarations, the figure files are next to the manuscript, cover\_letter.pdf is the cover letter, and supplementary.pdf is the supplementary information. Write the values into $\langle$\textit{sub}$\rangle$ itself, keeping its format. Use $\langle$\textit{scratch}$\rangle$ for any scratch files and do not modify any other file in $\langle$\textit{dir}$\rangle$.
\end{quote}

\end{document}